\documentclass[a4paper,11pt]{article}
\usepackage[hmargin=23.5mm,vmargin=22mm,headheight=14pt]{geometry}
\usepackage[T1]{fontenc}
\usepackage{lmodern,amsmath,amssymb,amsthm,mathtools,microtype,enumitem,needspace,booktabs,fancyhdr}
\usepackage[hidelinks]{hyperref}
\hypersetup{pdftitle={Group Steiner Tree and Directed Submodular Orienteering},pdfauthor={Amir Belgi and Zeev Nutov},bookmarksnumbered=true}
\newcommand{\defn}[1]{{\normalfont\bfseries\boldmath #1}}
\newcommand{\hd}[1]{\par\needspace{3\baselineskip}\addvspace{7pt plus 1pt minus 2pt}\noindent\textbf{#1.}\enspace\ignorespaces}
\usepackage{tikz}
\usetikzlibrary{arrows.meta,positioning}
\usepackage{array}
\newcommand{\piccap}[1]{\par\smallskip\refstepcounter{figure}{\small\textbf{Figure~\thefigure.} #1\par}}
\newcommand{\collect}{\textsc{Collect}}
\newcommand{\opt}{\mathrm{OPT}}
\newcommand{\exc}{\operatorname{exc}}

\newcommand{\newhead}[1]{\par\needspace{5\baselineskip}\subsection{#1}}

\newtheorem{thm}{Theorem}
\newtheorem{lem}[thm]{Lemma}
\newtheorem{prop}[thm]{Proposition}
\newcounter{algo}
\newenvironment{algorithmic}[1]{\par\medskip\noindent
\begin{minipage}{\linewidth}\refstepcounter{algo}\hrule height .55pt\smallskip
\textbf{Algorithm \thealgo.}\enspace #1\par\smallskip\hrule height .3pt
\begin{enumerate}[leftmargin=1.85em,topsep=5pt,itemsep=3pt,parsep=0pt]}{
\end{enumerate}\hrule height .55pt\end{minipage}\par\smallskip}
\setlist[enumerate]{leftmargin=2em,topsep=4pt,itemsep=3pt,parsep=0pt}
\newtheorem{cor}[thm]{Corollary}

\setlist[itemize]{leftmargin=1.55em,topsep=4pt,itemsep=3pt,parsep=0pt}
\begin{document}
\thispagestyle{plain}

\begin{center}
{\LARGE\bfseries Group Steiner Tree and\\[4pt]Directed Submodular Orienteering\par}
\vspace{14pt}
\begin{minipage}[t]{.43\linewidth}\centering
{\large Amir Belgi}\par{\small Independent Researcher, Israel}
\end{minipage}%
\begin{minipage}[t]{.56\linewidth}\centering
{\large Zeev Nutov}\par{\small The Open University of Israel, Ra'anana, Israel}
\end{minipage}
\end{center}

\begin{abstract}
For Group Steiner Tree with $g$ groups on an undirected graph with $n$ vertices, we improve the $O(\log n\log g)$ bound of Hajiaghayi and Yun to $O(\log\min\{n,g\}\log g)$. This gives $O(\log^2 g)$ for every $n$. The exponent of $\log g$ is optimal unless NP has quasipolynomial-time Las Vegas algorithms. The same upper bound holds for quotas with unequal supplies. If a tree of cost $B$ meets all $g$ quotas, we find one of cost $O(B\log g)$ meeting at least half in full.

Our main tool is a deterministic polynomial-time $O(\log n)$-approximation for directed submodular orienteering, improving Rohwedder's $2^{O(\sqrt{\log n\log\log n})}$ bound. It respects the length budget and extends to time windows, answering both versions of a question of Chekuri and P\'al. Our search revises earlier choices. In $N$ steps it replaces $O(N\log N)$ positions, independently of the number of choices per step. For Group Steiner Tree, $N=O(g)$ suffices. We also obtain an $O(\log^3 d)$-approximation for Generalized Connectivity with $d$ pairs of groups.
\end{abstract}

\section{Introduction}

In \defn{Group Steiner Tree} we seek a cheapest tree containing a root $r$ and meeting each of $g$ vertex sets called \defn{groups} in an undirected graph with nonnegative edge costs. One vertex per group certifies feasibility. Can the approximation ratio depend only on $g$?

On $n$ vertices, Garg, Konjevod and Ravi~\cite{gkr} with the tree embedding of Fakcharoenphol, Rao and Talwar~\cite{frt} give ratio $O(\log^2 n\log g)$. Hajiaghayi and Yun~\cite{hy} obtained $O(\log n\log g)$, which gives $O(\log^2 g)$ for $n$ polynomial in $g$. We obtain $O(\log^2 g)$ for all $n$. The graph size affects how many choices a step admits. The loss depends only on the number of steps.

\hd{From groups to quotas}
Suppose ten groups each require ten members. Visiting five members per group earns half the reward but finishes no group. We show how to finish five. When progress stalls, we give priority to vertices that helped unfinished groups.

Write $c(T)$ for the cost of a tree and $a_i(X)=\sum_{v\in X}a_{iv}$ for the supply in row $i$, where $a_{iv}\ge0$. A \defn{reward} is a monotone submodular function $f$ on vertex sets with $f(\varnothing)=0$. The gain from adding a vertex can only decrease as the set grows. A \defn{value oracle} returns $f(X)$ on input $X$. Write $f(T)=f(V(T))$, and similarly for supplies. Logs are binary, at least one in asymptotic bounds.

\begin{thm}[Half coverage]\label{master}
Let $G=(V,E)$ be an undirected graph with nonnegative edge costs, $r\in V$, $B>0$ and $s\ge1$ an integer. In each setting a deterministic polynomial-time algorithm returns a tree $A$ through $r$ of cost $O(B\log\min\{n,s\})$. The guarantee holds for every tree $T$ through $r$ of cost at most $B$.
\begin{enumerate}[label=\textup{(\roman*)}]
\item \defn{Witnesses.} Given a reward $f$ by a value oracle, the algorithm achieves
\[
          f(A)\ge\tfrac12 f(Y)\qquad
            \text{for every }Y\subseteq V(T)\text{ with }|Y|\le s .
\]
\item \defn{Quotas.} Given $s$ supply rows, put $f(X)=\sum_{i=1}^s\min\{1,a_i(X)\}$. Then $f(A)\ge f(T)/2$. If $T$ meets all the quotas $a_i(T)\ge1$, the same $A$ meets at least $\lceil s/2\rceil$ of them in full.
\end{enumerate}
Both assertions also hold for closed walks through $r$ in a directed graph, with length in place of cost.
\end{thm}

Only directed quotas use the constant ratio for additive orienteering of Zhao and Xiao~\cite[Theorem~1]{zdir}.

Each search history has $O(s)$ steps. In (i) we know $s$ but neither $T$ nor its \defn{witnesses} $Y$. In (ii) $s$ counts rows. A row with supply $1/n$ per vertex needs $n/2$ vertices for half its value.

\newhead{Consequences for Steiner trees}

In \defn{Weighted Covering Steiner Tree} we require $a_i(T)\ge q_i$ for $g$ nonnegative quotas. Unit supplies on group members and zero elsewhere give \defn{Covering Steiner Tree}~\cite{krs}. Unit quotas then give Group Steiner Tree.

\begin{cor}\label{cover}
Group Steiner Tree and Weighted Covering Steiner Tree each admit an approximation ratio of $O(\log\min\{n,g\}\log g)$, hence $O(\log^2 g)$. If $s$ vertices of a tree through $r$ of cost $C$ meet all $g$ groups, the Group Steiner Tree algorithm returns a tree of cost $O(\log s\log g)C$.
\end{cor}
\begin{proof}
Guess a budget $B$ between $C$ and $2C$ as in Section~\ref{trials}. Count the remaining groups met. This reward is submodular, and the same $s$ witnesses attain its full value in every round. Theorem~\ref{master}(i) therefore halves the number left. After at most $1+\lfloor\log g\rfloor$ rounds take a spanning tree of the union. One witness per group gives $s\le\min\{n,g\}$.

For weighted covering discard zero quotas and divide each remaining row by its quota. Apply Theorem~\ref{master}(ii) to the unfinished rows with their original supplies. Each call finishes at least half. The same budget works since the comparison tree still meets every remaining quota.
\end{proof}

\hd{The proof for ordinary groups}
Double an optimum tree and mark one visit per group. Theorem~\ref{walk}(i) competes with the marked visits. Repetition on the remaining groups gives half coverage in Section~\ref{collect}. The walk proof in Section~\ref{search} uses two bounds from Appendix~\ref{histproof}. One bounds the total length of the suffixes replaced during a search. The other bounds the number of states. Only quotas need Section~\ref{exact}, since even one quota may require arbitrarily many vertices.

\hd{Sharpness}
Halperin and Krauthgamer~\cite{hk} rule out ratio $O(\log^{2-\epsilon}g)$ for any fixed $0<\epsilon<1$, even on trees, unless NP has quasipolynomial-time Las Vegas algorithms. Thus the logarithmic exponent in \emph{each} part of Theorem~\ref{master} is optimal under this assumption. A cost of $O(B\log^{1-\epsilon}s)$ in either part, applied to ordinary groups, would give precisely the excluded ratio.

\newhead{Directed submodular orienteering}

Given a directed graph with nonnegative arc lengths, vertices $a,b$, a length budget $B$ and a reward $f$, we seek an $a$--$b$ walk of length at most $B$ maximizing the reward of its distinct vertices. In the version with \defn{time windows}, a customer earns credit only if served at its vertex during an allowed time interval. Waiting is permitted.

Chekuri and P\'al~\cite{cp} gave a logarithmic approximation in quasipolynomial time. Their main open question~\cite[Section~5]{cp} asks for a polynomial-time polylogarithmic approximation with and without time windows. For ordinary walks, Rohwedder and Zenklusen~\cite{rz} obtained ratio $O(n^\epsilon)$ for every fixed $\epsilon>0$, and Rohwedder~\cite{roh} improved it to $2^{O(\sqrt{\log n\log\log n})}$.

We obtain $O(\log k)$ for both versions, where $k$ counts distinct vertices visited or customers served by an optimum walk. We try all witness bounds and keep the best walk. Chekuri and P\'al~\cite[Theorem~4.1]{cp} prove $\log^{1-\epsilon}\opt$ hardness for integer rewards even on undirected graphs under the assumption above. For additive rewards and one window per customer, Zhao and Xiao~\cite[Theorem~2]{zdir} obtain $O(\sqrt{\log n/\log\log n})$. We allow several windows. Appendix~\ref{windproof} also treats capped supplies with one window.

\hd{Why the graph size disappears}
The walk takes $N=O(s)$ steps. Each step earns a fixed credit, possibly at many vertices. Two walks reaching the same vertex with the same length left may have collected different rewards. Keeping only one can destroy the value of the next part of the walk. Keeping all can take exponential space.

We adapt the history exchanges of Hajiaghayi and Yun~\cite[Section~6.1]{hy}. An exchange preserves the last letter and costs the suffix length after the longest common prefix. Their deterministic procedure bounds the average total cost over the records~\cite[(10)]{hy}. Our next choice depends on the revised history, so we need a bound along \emph{every} execution.

An exchange preserves the endpoint and a counter measuring excess length over a shortest path in discrete units. We bound the total cost on every execution by $O(N\log N)$, independently of the alphabet size. For Group Steiner Tree $N=O(g)$ suffices even with $n$ possible sites per step.

Follow a comparison walk of reward $W$. Give each step credit of order $W/(N\log N)$. Deleting earlier steps can only increase the remaining value. Each insertion costs at most one credit. Thus for a small enough constant even all the changes together cannot exhaust the comparison value. A full history earns $N$ credits, or $\Omega(W/\log N)$.

\hd{Further applications}
For Generalized Connectivity, each demand is a pair of groups. A single component must meet both groups of the pair. The number of demands served by a tree is not submodular. We request just one group of each pair at a time and switch to the other group after a hit. Pairing successive hits gives $O(\log^3 d)$ for $d$ demands, improving to $O(\log^2 d)$ when a constant number of components of an optimum forest suffice.

\begin{table}[htb]
\centering
\caption{Selected approximation ratios. All our algorithms run in polynomial time.}\label{results}
\smallskip
\small\setlength{\tabcolsep}{2.6pt}\renewcommand{\arraystretch}{1.17}
\begin{tabular*}{\linewidth}{@{\extracolsep{\fill}}lll r@{}}
\toprule
Problem & Earlier bound & This paper & Result\\
\midrule
Group Steiner Tree & $\log n\log g$ \cite{hy} & $\log\min\{n,g\}\log g$ & Cor.~\ref{cover}\\
Covering Steiner Tree & $\log n\log L\log g$ \cite{frt,gs} & $\log\min\{n,g\}\log g$ & Cor.~\ref{cover}\\
Directed submodular orienteering & $\psi(n)$ \cite{roh} & $\log k$ & Thm.~\ref{walk}\\
\quad with time windows & $\log\opt$ (QP) \cite{cp} & $\log k$ & Cor.~\ref{windowcor}\\
Two matroids, size $K$ & $\log K$ (QP) \cite{crsv} & $\log K$ & Cor.~\ref{matroid}\\
Generalized Connectivity & $\log^2 n\log^2 d$ \cite{cegs} & $\log^3 d$ & Cor.~\ref{gc}\\
Group ATSP & $\psi(n)\log g$ \cite{cp,roh} & $\log^2 g$ & Cor.~\ref{atsp}\\
Polymatroid Steiner Tree & $\log^{2+\epsilon}n\log Q$ \cite{calz} & $\log^2 Q$ & Cor.~\ref{poly}\\
Multiroot covering & $\log n\log L\log g$ \cite{zx} & $\log^2 g$ & Cor.~\ref{multi}\\
Point-to-Point, $d$ scenarios & $\log^{3+\epsilon} n$ \cite{nv} & $\log^2 d$ & Cor.~\ref{multi}\\
Latency with supply quotas & $\log^2 n$ \cite{im} & $\log\min\{n,g\}$ & Cor.~\ref{lat}\\
Isolation and Adaptive TSP & $\log^2 n\log m$ \cite{gnr} & $\log^2 m$ & Cor.~\ref{adaptive}\\
\bottomrule
\end{tabular*}
\par\smallskip
\begin{minipage}{\linewidth}\footnotesize
We suppress big-$O$ notation. QP denotes quasipolynomial time. For time windows the earlier bound uses integer rewards of optimum value $\opt$. Here $\psi(n)=2^{O(\sqrt{\log n\log\log n})}$, $L$ is the largest group size and $\epsilon>0$ is fixed. The earlier covering and latency bounds use cardinality quotas. The charge bound of~\cite[Section~4.3]{nv} assumes polynomially bounded integer charges and polynomially many scenarios. For Polymatroid Steiner Tree we simplify the bound of~\cite[Theorem~3]{calz}. Here $Q$ is the target and $m$ counts scenarios in the last row.
\end{minipage}
\end{table}

\hd{Relation to earlier work}
Our proof of the $O(\log^2 g)$ bound builds on the history exchanges of Hajiaghayi and Yun~\cite[Section~6.1]{hy}. In an earlier unpublished draft we used local averaging to obtain a deterministic polynomial-time $O(\log^3 g)$-approximation for Group Steiner Tree and Covering Steiner Tree with cardinality quotas.

Chen and Zhu~\cite{cz} give ratio $O(\log^{1+\epsilon}n\log g/(\epsilon\log\log n))$. Chekuri and P\'al~\cite{cp} and Chekuri, Even and Kortsarz~\cite[p.~33]{cek} asked about avoiding the reduction to trees. Khandekar, Kortsarz and Nutov~\cite[Section~1.3]{kkn} discussed this question for fault tolerance. The dependence on $g$ alone is a separate issue. Our bound does not imply $O(\log L\log g)$ for the largest group size $L$.

Our directed solutions are walks. Doubling a branching tree to obtain a walk requires undirected edges. For Directed Steiner Tree with $k$ terminals, Grandoni, Laekhanukit and Li~\cite{gll} give a quasipolynomial-time $O(\log^2 k/\log\log k)$-approximation. Ghuge and Nagarajan~\cite[Section~3]{gn} obtain the same ratio for the directed polymatroid problem in which the arborescence must contain a matroid base. Here $k$ is the rank of the matroid.

\hd{Organization}
Section~\ref{walks} derives half coverage from orienteering, Section~\ref{search} proves the orienteering theorem and Section~\ref{apps} gives applications. The appendices cover histories, service times and further applications.
\section{From orienteering to half coverage}\label{walks}

Fix endpoints $a,b$ and a budget $B\ge0$. A \defn{feasible walk} goes from $a$ to $b$ and has length at most $B$. Lengths are nonnegative. The endpoints may coincide, and the stationary walk is allowed. A vertex visited repeatedly contributes just once. For a value oracle reward and for capped supplies, respectively, consider the benchmarks
\[
 W_{\rm wit}=\max_{P}\ \max_{\substack{Y\subseteq V(P)\\|Y|\le s}} f(Y),
 \qquad
 W_{\rm cap}=\max_{P}\ \sum_{i=1}^s\min\{b_i,a_i(P)\},
\]
where $P$ ranges over feasible walks and $b_i\ge0$. Write $f$ also for the sum of capped supplies in the second setting.

\needspace{10\baselineskip}
\begin{thm}[Orienteering]\label{walk}
For either benchmark in a directed or undirected graph, a deterministic polynomial-time algorithm reports infeasibility or returns a feasible walk of reward at least
\begin{enumerate}[label=\textup{(\roman*)}]
\item $W_{\rm wit}/O(\log s)$ for a reward given by a value oracle, or
\item $W_{\rm cap}/O(\log s)$ for $s$ rows of capped supplies.
\end{enumerate}
In \textup{(ii)} a deterministic $\rho$-approximation for additive orienteering with prescribed endpoints suffices for a factor $O(\log s+\rho)$.
\end{thm}

Part (i) with $s=n$ gives the ordinary orienteering result. When $s>n$, we may use (i) with all $n$ vertices as possible witnesses for either reward. Thus $\log\min\{s,n\}$ suffices throughout.

\hd{Which results use additive orienteering}
Part (i) and the submodular time-window guarantee in Corollary~\ref{windowcor} use no additive subroutine. For (ii) in undirected graphs we use Chekuri, Korula and P\'al~\cite[Theorem~1.1]{ckp}. In directed graphs we use Zhao and Xiao~\cite[Theorem~1]{zdir}, hence the same dependence for directed quota completion and weighted Group ATSP. The refinement in Corollary~\ref{winrow} uses their Theorem~2. The two-matroid application uses the reduction of~\cite[Theorem~3]{crsv}.

\newhead{Collecting half the reward}\label{collect}

Call a tree through $r$ in an undirected graph or a closed walk through $r$ in a directed graph a \defn{rooted solution}. Its cost is the edge cost of the tree or the length of the walk.

\begin{center}
\begin{minipage}{.96\linewidth}
\hrule height .55pt\smallskip
\textbf{Procedure} \collect\par\smallskip
\textbf{Input.} A root $r$, budget $B$, and either a reward $f$ with witness bound $s$ or a sum $f$ of $s$ capped supply rows.\par\smallskip
\textbf{Output.} A rooted solution $A$ of cost $O(B\log\min\{s,n\})$. For every rooted solution $T$ of cost at most $B$,
\[
 f(A)\ \ge\ \tfrac12
 \begin{cases}
 \max\{f(Y):Y\subseteq V(T),\ |Y|\le s\} &\text{for witnesses},\\
 f(T) &\text{for capped supplies}.
 \end{cases}
\]
\vspace{-5pt}\hrule height .55pt
\end{minipage}
\end{center}

Double the edges of a comparison tree to obtain a closed walk of length at most $2B$. For a comparison tour use the tour itself with budget $B$. Let $\alpha$ be a known upper bound on the approximation factor of Theorem~\ref{walk}, as given in Section~\ref{account}.

Start with $P=\varnothing$. In each of $\lceil\alpha\rceil$ rounds apply Theorem~\ref{walk} with endpoints $r,r$, the corresponding length budget and the \defn{residual reward}
\[
                         f_P(X)=f(P\cup X)-f(P).
\]
Add the visited vertices to $P$. For trees take a spanning tree of the union of the walks. For tours concatenate them. This gives the asserted cost.

Fix any comparison of value $W$. In (i) its witnesses have residual value at least $W-f(P)$. In (ii) the residual has caps $(b_i-a_i(P))_+$ and zero supplies on $P$, and the comparison walk has the same lower bound on its residual value. While $f(P)<W/2$, each call adds at least $W/(2\alpha)$. Thus \collect\ earns half the value without knowing $W$. This argument of Chekuri and P\'al~\cite[Section~4]{cp} also shows, by considering ordinary groups, that improving the exponent of $\log s$ in either part of Theorem~\ref{walk} would contradict the hardness in Section~1.

\newhead{Completing half the quotas}\label{exact}

Recall the ten groups of Section~1. A tree can earn half the reward by supplying half of every quota. To finish rows we first connect a set $H$ and measure each unfinished row in units of its remaining deficit. Thus the last $1/100$ of a quota counts as much as an entire new quota. We keep these units fixed during one attempt, as in the normalization for knapsack-cover inequalities~\cite{cflp}.

The choice of $H$ is crucial. We will use the following prices to recognize an expensive choice.

\begin{lem}[Connection prices]\label{prices}
For $H$ containing $r$ there are computable prices $p_v\ge0$, zero at $r$ and outside $H$, with the following properties. We can connect $H$ by a tree or a tour, respectively, of cost $O(C)$ for $C=\sum_v p_v$. Every comparison solution $T$ of cost at most $B$ satisfies
\[
                             \sum_{v\in V(T)}p_v\le 2B.
\]
Here $H$ lies in the component of $r$, or its strongly connected component for tours.
\end{lem}
\begin{proof}
Measure distances in the original graph and restrict them to pairs of vertices in $H$. For trees, let $p_v$ be the cost of the parent edge of $v$ in a minimum spanning tree rooted at $r$. Delete the parent edges of vertices in $H\cap V(T)$ other than $r$. Each remaining component contains exactly one vertex of $H\cap V(T)$, its root. A doubled traversal of $T$ shortcut to the common vertices reconnects the components for at most $2B$. Minimality bounds the cost deleted by $2B$.

For directed tours let $C$ be the minimum cost of a nonnegative circulation on $H$ sending at least one unit into every nonempty $U\subseteq H\setminus\{r\}$. By balance, the flow entering $U$ equals the flow leaving it, so the total crossing flow is at least two. Taking complements gives the same constraint on cuts containing $r$. This is the Held--Karp relaxation of Svensson, Tarnawski and V\'egh~\cite[Theorem~1.1 and Section~2.1]{stv}, whose algorithm gives a tour of cost $O(C)$. The primal and dual can be solved in polynomial time by cut separation, with an optimal dual of polynomial support.

Assign the dual weight $y_U$ of each cut to any vertex of $U$, as in the cost allocation of Toriello and Uhan~\cite{tu}. Since the balance constraints have zero right-hand sides, the prices sum to $C$. Shortcut $T$ to a closed walk $T'$ on $H\cap V(T)$. It contains $r$ and enters every cut meeting $V(T)$. Summing the dual arc inequalities around $T'$ cancels the vertex potentials. Thus
\[
  \sum_{v\in V(T)} p_v
  \le \sum_{U:\,U\cap V(T)\ne\varnothing}y_U
  \le c(T')\le c(T)\le B .
\]
If $H=\{r\}$ take all prices zero.
\end{proof}

We use a weighted form of partial coverage. Give the $s$ rows positive weights $w_i$ summing to one and normalize the quotas to one. Write $w(J)=\sum_{i\in J}w_i$ and $h(T)=w(\{i:a_i(T)\ge1\})$.

\begin{prop}[Weighted partial coverage]\label{propquota}
For $0<\eta\le1/8$ we can find a rooted solution $A$ such that for every rooted solution $T$ of cost at most $B$,
\begin{equation}\label{partial}
   c(A)=O\bigl(B\log(\min\{s,n\})/\eta\bigr),\qquad
   h(A)\ge h(T)-4\eta .
\end{equation}
The running time is polynomial in the input size and $1/\eta$.
\end{prop}

\begin{proof}
Work in the component of Lemma~\ref{prices}. Scores determine $H$. If connecting $H$ is expensive, little of its price can lie on $T$, so we lower scores in proportion to prices. If a purchase fails and the current solution is poor, earlier purchases must contain much of the supply of $T$. We raise the scores of the vertices providing it. A restart commits no edges.

\begin{algorithmic}{Completing quotas}\label{quotaalg}
\item Start with $x=0$ and save the root alone as a candidate.
\item Set $H=\{r\}\cup\{v:x_v>0\}$. Compute the prices of Lemma~\ref{prices}. If $C>4B/\eta$, set $u=-p/C$ and go to Step~5.
\item Connect $H$. Set $P=\varnothing$ and fix $d_i=1-a_i(H)$ for this attempt.
\item Set $I=\{i:a_i(P)<d_i\}$. If $I=\varnothing$, return the current solution. Otherwise run \collect\ with budget $B$ for the capped reward
\[
  f_I(X)=\sum_{i\in I} w_i\min\{1,a_i(X\setminus(H\cup P))/d_i\}.
\]
If the result earns at least $\eta$, keep it, add its vertices outside $H$ to $P$ and repeat Step~4. Otherwise save the current solution and set
\[
               u_v=\mathbf1_{\{v\in P\}}\sum_{i\in I}w_i a_{iv}/d_i .
\]
\item Discard the current attempt and set $x\gets x+u$. After $\lceil4n/\eta^2\rceil$ restarts return a saved candidate maximizing $h$. Otherwise go to Step~2.
\end{algorithmic}

Take a spanning tree of the union or concatenate tours. Count all transit vertices for $h$. Deficits ignore those used solely to connect $H$. Each row earns less than $w_i$ in total before closing and at most $w_i$ on closing, because its denominator is fixed and no supply is counted twice. Hence fewer than $2/\eta$ purchases are accepted in an attempt. Lemma~\ref{prices} and the cost of \collect\ give the cost bound in~\eqref{partial}.

\hd{Why restarts work}
Fix $T$ and suppose all saved candidates have weight below $h(T)-4\eta$. Use the shifted indicator
\[
                       z=\mathbf1_{V(T)}-\eta\mathbf1 .
\]
At each restart
\begin{equation}\label{perceptron}
               \|u\|_1\le1,\qquad x\cdot u\le0,\qquad z\cdot u>\eta/2.
\end{equation}
Indeed, we subtract only at positive scores and add only at nonpositive scores. The absolute mass is one at a price restart and at most one at a failed purchase since $a_i(P)<d_i$ in every open row. For the last inequality consider the two cases.
\begin{itemize}
\item If $C>4B/\eta$, Lemma~\ref{prices} gives $z\cdot u=\eta-\sum_{v\in V(T)}p_v/C>\eta/2$.
\item At a failed purchase let $J$ be the open rows met by $T$. Since the candidate just saved meets every row outside $I$, we have $w(J)>4\eta$. For $i\in J$, $T$ supplies at least $d_i$ outside $H$. Divide by $d_i$ and separate the supply already in $P$ from the fresh supply, which we may cap at one. Summing gives
\[
             4\eta<w(J)\le \sum_{v\in V(T)}u_v+ f_I(V(T)).
\]
The guarantee of \collect\ gives $f_I(V(T))<2\eta$. Hence $z\cdot u>2\eta-\eta=\eta$.
\end{itemize}
Now apply the perceptron argument~\cite{nov}. By~\eqref{perceptron}, $\|x+u\|_2^2\le\|x\|_2^2+1$. After $t>0$ restarts,
\[
              t\eta/2<z\cdot x\le\|z\|_2\|x\|_2\le\sqrt{nt}.
\]
This contradicts the restart limit. The two loop bounds give the running time.
\end{proof}

\hd{Proof of Theorem~\ref{master}}
Section~\ref{collect} proves (i). For (ii) apply Proposition~\ref{propquota} with equal weights and $\eta=1/8$. If $T$ meets every quota,~\eqref{partial} completes at least half, hence also earns at least $s/2$. If the returned solution earns less than $s/2$, combine it with one call to \collect\ on the original reward. This ensures half the comparison value for every $T$ at the same asymptotic cost.

\newhead{Budgets and input conventions}\label{trials}

Costs, lengths, budgets, supplies, quotas, caps, weights, window endpoints, $\eta$ and oracle answers are rationals of polynomial encoding length given in binary. We count oracle calls and ordinary bit operations. The scores above sum polynomially many rational increments of polynomial bit length.

For covering, test feasibility on the root component and test zero cost on the subgraph of zero-cost edges, using strong connectivity for tours. For positive cost start with the least positive edge cost and double until the budget is at least $n^2$ times the largest. Some budget lies between the optimum and twice the optimum. Indeed, even a tour can be shortcut between successive first visits and back to the root, using at most $n$ shortest paths. Try all relevant witness bounds from $1$ to $n$ and all roots if none is prescribed. Retain the cheapest feasible result, discarding failed trials after the stated number of rounds.
\section{Searching for a walk}\label{search}

We prove Theorem~\ref{walk}. Fix a target credit $u$. In the witness setting a step claims $u$ at one vertex. In the capped setting a step can collect $u$ from many sites along a subwalk. The search aims for $N$ steps. Its state remembers enough of the walk to decide which steps are legal, while allowing earlier steps to change.

\newhead{Histories}

A \defn{history} is a word over an alphabet of size $m\ge1$. The empty word is legal and legality is closed under prefixes. A rule lists the legal next letters of each legal word. The list may be empty. As in Hajiaghayi and Yun~\cite[Section~6.1]{hy}, an exchange preserves the last letter. We use their exchange cost $\Delta(x,y)$ for words of equal length, defined as that length minus the length of their longest common prefix. We count every position from the first difference onwards.

Consider a rule allowing just the prefixes of $00,10,001$. Starting at the empty word, choose $1$ and then $0$. At this point the search may replace $10$ by $00$, keeping the last letter. It can now choose $1$. The stored word $001$ is legal although the letters chosen spell $101$.

\needspace{13\baselineskip}
\begin{lem}[History search]\label{history}
Let $N\ge2$ be a power of two. In time polynomial in $m,N$ and the time to evaluate the rule we can construct a layered graph with the following properties.
\begin{enumerate}
\item A state in layer $t$, $0\le t\le N$, stores a legal word of length $t$. The initial state stores the empty word.
\item A state storing $w$ in layer $t<N$ has one transition for each legal next letter $z$ and no others. The target in layer $t+1$ stores a word $w'$ ending in $z$.
\item Every path from the initial state, called an \defn{execution}, satisfies
\[
                \sum_{w\,\xrightarrow{z}\, w'} (1+\Delta(wz,w'))\le \Lambda N
\]
for a known $\Lambda=O(\log N)$ independent of $m$.
\end{enumerate}
\end{lem}

The unit counts the append. We then pay once for every position in the new suffix, including any letters that stayed the same. The choice of the next letter depends on the word left by the preceding replacement, so an average bound would not suffice. Appendix~\ref{histproof} gives the construction.

\newhead{Encoding length}\label{length}

Use shortest path distances $d$ and report infeasibility if $d(a,b)>B$. We count the named vertices, or \defn{sites}, including internal sites of additive subwalks. Expanding links at the end can only help. We use the excess argument of Rohwedder~\cite[Section 5]{roh}.

The \defn{slack} of $v$ is $B-d(a,v)-d(v,b)$. Split a comparison walk at an occurrence of minimum slack $\sigma$. By subadditivity one part has at least half the comparison value, counting only witnesses in (i). Orient the walk so this part comes first. Reversing all arcs and interchanging $a,b$ preserves all slacks. Try both orientations and all nonnegative site slacks $\sigma$. Retain as sites the vertices of slack at least $\sigma$, including the endpoints.

For a piece $P$ from $x$ to $y$ its \defn{excess} is
\[
                        \exc(P)=c(P)+d(a,x)-d(a,y).
\]
Excess is nonnegative and the distance terms telescope over consecutive pieces. The chosen first part ending at $v$ has excess at most $B-d(v,b)-d(a,v)=\sigma$. In (i) shortcut it to its endpoints and one occurrence of each witness on it, leaving at most $s+2$ occurrences. In (ii) keep all its sites.

In (i) cap $s$ at $n$. Let $N$ be the least power of two at least $s+2$. Put $\delta=\sigma/N$ and charge a piece $\lceil\exc(P)/\delta\rceil$ length units. For $\sigma=0$ allow only zero excess at zero charge. At most $N$ successive pieces of the chosen part with disjoint traversals use at most $2N$ units, since their excess sums to at most $\sigma$ and each rounding adds less than one. Consecutive pieces may share an endpoint.

\begin{lem}[Length repair]\label{repair}
A walk from $a$ on retained sites charged at most $2N$ units yields two feasible $a$--$b$ walks covering all its sites.
\end{lem}
\begin{proof}
Finish directly from the last site $y$ to $b$. The resulting length is at most
$d(a,y)+2\sigma+d(y,b)\le B+\sigma$. If it is at most $B$ we are done. Otherwise take the longest prefix that can finish directly within $B$, ending at $x$. The split can fall inside a step. Let $v$ be the next site and $l$ the length through that occurrence. Since $l+d(v,b)>B$,
\[
                      d(a,v)\le B-\sigma-d(v,b)<l-\sigma.
\]
Going directly to $v$ and following the suffix saves more than $\sigma$. This gives the second feasible walk.
\end{proof}
\begin{center}
\begin{tikzpicture}[x=1cm,y=.64cm,>=Stealth, every node/.style={font=\small}]
\draw[very thick,->] (0,1)--(3.3,1); \draw[dashed,->] (3.3,1)--(8,1);
\draw[dashed,->] (0,0)--(4.7,0); \draw[very thick,->] (4.7,0)--(8,0);
\foreach \x/\y/\lab in {0/1/a,3.3/1/x,8/1/b,0/0/a,4.7/0/v,8/0/b}
 {\fill (\x,\y) circle(1.5pt); \node[above,inner sep=3.5pt] at (\x,\y) {$\lab$};}
\node[right] at (8.5,1) {keep the prefix};
\node[right] at (8.5,0) {keep the suffix};
\end{tikzpicture}\par
\piccap{Repairing a walk. Dashed links are shortest paths. The split may occur inside one step.}
\end{center}

\newhead{A common rule for earning credit}\label{credit}

Let $W^*$ be the benchmark. The largest singleton reward $\mu$ among sites of nonnegative slack satisfies $\mu\le W^*\le n\mu$, by individual feasibility and subadditivity. If $\mu=0$ return a shortest feasible walk. Try $\widehat W=2^j\mu$ for $0\le j\le\lfloor\log n\rfloor$. In the analysis fix the correct orientation and slack for an optimum walk and a guess with $W^*/2\le\widehat W\le W^*$.

Take $\rho=1$ for witnesses and let $\rho\ge1$ be a known factor bound for deterministic additive orienteering for caps. In the capped case discard rows with $b_i<\widehat W/(4s)$, losing at most $\widehat W/4$. Write $R_\varnothing$ for the resulting reward, unchanged for witnesses. The chosen comparison part has value at least $\widehat W/4$. Divide this lower bound among the changes of history and the pieces we may skip. Allowing a factor of two to spare gives the credit
\begin{equation}\label{unit}
                        u=\frac{\widehat W}{8(\Lambda+\rho)N}.
\end{equation}
Every retained cap is at least $u$.

The counter adds the rounded excess of each step separately. A letter specifies the end site $y$ and the \emph{cumulative} counter in $\{0,\ldots,2N\}$. Start at $a$ with counter zero. If the current site is $x$ and the counter increases by $j\ge0$, the step must have length at most
\begin{equation}\label{allow}
                        d(a,y)-d(a,x)+j\delta .
\end{equation}
Require $j=0$ when $\sigma=0$. Omit infeasible choices. Because the last letter survives every replacement, so do the current site and the total charge. The alphabet has size at most $n(2N+1)$.

\hd{What a credit rule must guarantee}
Each legal word $w$ defines a walk and a monotone subadditive residual reward $R_w$ with $R_w(\varnothing)=0$. The two rules below have three properties.
\begin{enumerate}[label=\textup{(\alph*)}]
\item Appending a legal $z$ spends at most one credit on any set $X$,
\begin{equation}\label{drop}
                  R_w(X)-u\le R_{wz}(X)\le R_w(X).
\end{equation}
\item A legal word of length $t$ describes a walk of reward at least $tu/2$.
\item The comparison part admits the following trace. From the current site choose a prefix of the remaining sequence ending at $y$ that certifies a legal step to $y$ with the rounded excess of this prefix. Skip the occurrences strictly before that occurrence of $y$. Alternatively stop and skip the remainder. If the trace stops before layer $N$, all skipped pieces $X$ together satisfy
\begin{equation}\label{discard}
                    \sum_{\text{skipped pieces}} R_w(X)\le N\rho u ,
\end{equation}
with $w$ the word at the time of the skip.
\end{enumerate}
The length counter in (c) fits by Section~\ref{length}. This trace is only an existence argument. The algorithm never needs the comparison walk.

\hd{Witnesses}
Go directly to $y$ if the step fits~\eqref{allow} and $R_w(\{y\})\ge u$. For a word of length $t$ let $P_i$ consist of the end sites of the first $i$ letters, with $P_0=\varnothing$. Set
\begin{equation}\label{chain}
                    R_w(X)=\min_{0\le i\le t}\{f(X\cup P_i)-iu\}.
\end{equation}
As a first site, a vertex worth $3u$ can pay for three consecutive steps there, leaving singleton residuals $2u,u,0$. The walk earns the reward only once. Each step spends a different part of it.

The appended term in~\eqref{chain} is at least the old last term minus $u$, proving (a). The test for step $i$ using the term $i-1$ gives $f(P_i)\ge iu$, proving (b) and normalization. Monotonicity is immediate. For $X,Y$ choose minimizing indices $i\le j$, interchanging the sets if needed. By submodularity and monotonicity,
\[
 f(X\cup P_i)+f(Y\cup P_j)\ge f(X\cup Y\cup P_j)+f(P_i)
                            \ge f(X\cup Y\cup P_j)+iu .
\]
Subtracting $(i+j)u$ gives $R_w(X)+R_w(Y)\ge R_w(X\cup Y)$.

For (c) choose the first occurrence $y$ with $R_w(\{y\})\ge u$, stopping if none exists. The direct link fits since shortcutting cannot increase excess. Each skipped occurrence has singleton value below $u$ at that time. By subadditivity and the bound of $s+2\le N$ on the number of occurrences, we get~\eqref{discard}.

\hd{Capped supplies}
Let $p_{iv}$ be the amount paid from $a_{iv}$, and $z_i=\sum_v p_{iv}$, initially zero. The prize of a site is its total unpaid supply in open rows, those with $z_i<b_i$. Run additive orienteering on the retained sites from $x$ to $y$ with bound~\eqref{allow}. The step is legal if the returned walk earns prize at least $u$ on its distinct sites.

Pay exactly $u$ from the unpaid supplies at its distinct sites, using rows open at the start of the step. Fix the order of rows and sites and break all ties deterministically. For example, if the first open row offers $0.6u$ and the second offers $0.8u$, take $0.6u$ and $0.4u$, even if the first row needs only $0.5u$ to close. Set
\[
          R_w(X)=\sum_i\min\left\{(b_i-z_i)_+,\sum_{v\in X}(a_{iv}-p_{iv})\right\}.
\]
This is a sum of capped additive functions. A payment of $c$ from a row decreases each argument of its minimum by at most $c$. Thus the minimum drops by at most $c$, proving (a) on summing. A row pays at most $b_i+u\le2b_i$ and never more than the supply visited. Hence its reward is at least half its payment, proving (b).

For (c) take the shortest prefix in number of occurrences with prize at least $\rho u$, stopping if none exists. The prefix certifies that the additive algorithm earns at least $u$. The skipped piece has prize less than $\rho u$ by minimality, and residual reward at most its prize. If the trace stops early there are at most $N$ pieces including the last. This proves~\eqref{discard}. Here we count pieces, whereas the witness proof counts occurrences. A piece can contain many sites of small individual value.

\newhead{The remaining value pays for every change}\label{account}

\begin{algorithmic}{Orienteering}\label{walkalg}
\item For each guess of direction, slack and reward, build the graph of Lemma~\ref{history} using the corresponding credit rule and do the following.
\begin{itemize}
\item Replay the word stored in each state of layer $N$.
\item For each such walk apply Lemma~\ref{repair}, keep the better walk and undo any reversal.
\end{itemize}
\item Return the best result over the guesses, including a shortest feasible walk as a fallback.
\end{algorithmic}

Fix the correct guesses. The trace in (c) starts at $a$ with the empty word. Keep the last occurrence of the chosen prefix as the start of the next prefix. A prefix consisting of just that occurrence is allowed. Redirection preserves the site and the length counter.

For stored word $w$ and remaining comparison sites $Y$ use the potential $\Phi=R_w(Y)$. When skipping $X$ leaves $Y'$ and we take a transition labelled $z$ to a word $w'$, the successive values are
\[
 R_w(Y)\ \xrightarrow{\text{skip}}\ R_w(Y')\
 \xrightarrow{\text{append}}\ R_{wz}(Y')\
 \xrightarrow{\text{redirect}}\ R_{w'}(Y').
\]
The first loss is at most $R_w(X)$ since $Y=X\cup Y'$, even with repeated sites. The second is at most $u$ by~\eqref{drop}. For the last, delete letters back to the longest common prefix of $wz,w'$. Deletion can only increase the residual. Inserting the new suffix costs at most $\Delta(wz,w')u$ by~\eqref{drop}.

If the trace stops early, skipping the remainder leaves $\Phi=0$. Summing the losses using~\eqref{discard} and Lemma~\ref{history} gives
\[
             \widehat W/4\le\Phi_{\rm initial}
                      \le N\rho u+\Lambda Nu=\widehat W/8,
\]
a contradiction. Thus some state reaches layer $N$. Its stored walk earns at least $Nu/2$. By subadditivity the better repaired walk earns at least $Nu/4\ge W^*/[64(\Lambda+\rho)]$. This proves Theorem~\ref{walk}.

\hd{Implementation}
Fix all tie breaking so that replay reconstructs the same steps and payments. Replaying a word uses polynomially many queries to the original value oracle in~\eqref{chain}, or calls to additive orienteering with explicit prizes. All payments use a common denominator of polynomial bit length. Lemma~\ref{history} gives polynomial time, albeit with a large exponent.

For completeness, the undirected case needs only the unit-prize factor three of Chekuri, Korula and P\'al~\cite[Theorem 1.1]{ckp}. Remove sites infeasible individually in the current call. Let $M$ be the largest remaining prize. If $M=0$ go directly. Otherwise put $\eta=M/(12n)$ and replace prize $c$ by $\lfloor c/\eta\rfloor$ copies at zero mutual distance, adding two endpoint copies even when the endpoints coincide. This gives at most $12n^2+2$ copies. If the optimum is $Z$, the optimum copy count is at least $Z/\eta-n$. Discounting the extra endpoints leaves prize at least $(Z-n\eta)/3-2\eta\ge Z/12$.
\section{Further applications}\label{apps}

\newhead{Generalized Connectivity}

A demand in \defn{Generalized Connectivity}~\cite{alon,cegs} is a pair $(S_i,T_i)$ of groups, its \defn{shores}. We seek a cheapest forest such that for each demand some component meets both shores. A tree meeting both shores \defn{serves} the demand. Taking $S_i=\{r\}$ for all $i$ gives Group Steiner Tree. Service is not submodular, even when the shores are two different singletons. We ask for one shore at a time, switching the request whenever it is met.

\begin{cor}\label{gc}
Generalized Connectivity with $d$ demands admits ratio $O(\log^3 d)$. More precisely, suppose the demands are assigned to $m$ trees of total cost $C$ and each tree has a single set of at most $s$ vertices meeting both shores of every demand assigned to it. The algorithm returns a forest of cost
\[
                          O(\log s\log m\log d)\,C .
\]
\end{cor}

\begin{proof}
Check feasibility in the full graph, contract zero-cost components and discard demands whose shores now intersect. A \defn{trial} fixes a root, budget and witness bound as in Section~\ref{trials}. Consecutive hits on opposite shores may be many rounds apart. The binary tree below gives us a way to buy both hits together and charge each round only once per level.

\begin{algorithmic}{One greedy purchase for pairs of groups}\label{algpairs}
\item In each trial start by requesting the first shore of every remaining demand.
\item Run $2^{\lceil\log(4d)\rceil}$ rounds. In each round apply Theorem~\ref{master}(i) with reward equal to the number of requests met. Record one hit for each request met and switch it to the other shore for the next round.
\item Put the returned trees in order at the leaves of a perfect binary tree. Each internal node offers a spanning tree of the union below it, which is connected since the root is fixed.
\item Over all trials buy an offered tree minimizing cost per remaining demand served, ignoring trees serving none. Delete all demands it serves.
\end{algorithmic}

Let $j$ demands remain. For each comparison tree still needed take one trial. If two comparison trees give the same trial, count its outputs twice in the analysis. Use a root on that tree and the given witness bound capped at $n$. Choose the first trial budget reaching the tree cost. It is at most twice that cost. Keep the original assignments even if contraction made two trees intersect. The designated witnesses of a tree assigned $w$ remaining demands meet at least $w$ requests in every round, whichever shores are requested. Its trial therefore records at least $w/2$ hits per round, possibly on other demands. Summing over the trials gives at least $j/2$ hits per round.

Omit unused trees, so $m\le d$. Let $t$ be the least power of two at least $4m$, so $4m\le t<8m$. Since $t$ and the number of leaves are powers of two, the first $t$ leaves form a perfect subtree. Within these rounds of each trial charge every hit after the first on a demand to the lowest common ancestor of this hit and its predecessor. These two hits meet opposite shores. For instance, hits in rounds $1,3,4$ charge the node spanning rounds $1$ through $4$ and the node spanning $3,4$. At most one consecutive pair of hits of a given demand straddles the midpoint of any fixed node. Thus the offered trees serve at least
\[
                             tj/2-mj\ \ge\ tj/4
\]
demands in total, counting multiplicity across offers. Each round contributes its cost to $\log t$ ancestors, so the total cost of these offers is $O(t\log m\log s)C$. The minimum density is therefore at most
\[
                    O(\log m\log s)\,C/j.
\] If the purchase serves $k$ remaining demands, charge them using
\[
                       \frac{k}{j}\ \le\ \sum_{i=j-k+1}^{j}\frac1i .
\]
These harmonic sums are disjoint over the iterations. Thus $\log m$ comes from the depth of the subtree and $\log d$ from greedy purchases. Take a spanning forest of the union and expand the free components. In an optimum forest we may take $s\le2d$ and $m\le d$, by designating one component and one witness per shore for each demand.
\end{proof}

\newhead{Tours and integer targets}

In \defn{Group ATSP} we seek a shortest directed closed walk through a root meeting each of $g$ groups. In the weighted version the visited vertices must meet $g$ supply quotas.

\begin{cor}\label{atsp}
Group ATSP and its weighted quota version admit ratio $O(\log^2 g)$.
\end{cor}
\begin{proof}
Concatenate the tours returned by Theorem~\ref{master} for the remaining groups or rows. Each call halves their number, as in Corollary~\ref{cover}. For ordinary groups, $s$ witnesses on a comparison tour through the prescribed root again give the sharper factor $O(\log s\log g)$. Only the weighted extension uses~\cite[Theorem~1]{zdir}.
\end{proof}

In \defn{Polymatroid Steiner Tree}~\cite{calz} a rooted tree must attain at least an integer target $Q\ge1$ for an integer-valued reward $f$.

\begin{cor}\label{poly}
Polymatroid Steiner Tree admits ratio $O(\log^2 Q)$. Relative to any tree through the root of cost $C$ with $s$ witnesses attaining $Q$, the cost is $O(\log s\log Q)C$.
\end{cor}
\begin{proof}
Truncate $f$ at $Q$. Scan the comparison tree, keeping only vertices with positive marginal. Discarded vertices stay redundant by diminishing returns, and integrality leaves at most $Q$ witnesses. After buying vertices $P$ use the residual reward $f_P$, which is again monotone and submodular. The same witnesses attain the entire deficit $Q-f(P)$, so Theorem~\ref{master}(i) halves this integer deficit in each call. Use the trials of Section~\ref{trials}.
\end{proof}

\newhead{Directed orienteering with time windows}\label{tw}

At time zero the walk starts at $a$ and must reach $b$ by time $B$. Each of $n$ customers can be served instantaneously at its site in any of its explicitly listed closed time windows. Waiting is allowed.\footnote{Under the visit convention of Chekuri and P\'al~\cite{cp}, credit an eligible initial visit at time zero on the source. For a later visit to $a$ require a nonempty return by starting at a new copy with the outgoing arcs of $a$. Check the stationary walk separately if $a=b$.} A value oracle gives the reward of the set of distinct customers served.

\begin{cor}\label{windowcor}
Directed submodular orienteering with time windows admits ratio $O(\log n)$ without increasing the budget. The ratio is $O(\log s)$ against any feasible set of at most $s$ customers.
\end{cor}
\begin{proof}
Keeping half the customers can lose all the reward. Zhao and Xiao~\cite[Lemma~16]{zdir} retain at least half by number in one schedule. Appendix~\ref{windproof} shows that two schedules on a polynomial list of times suffice to retain \emph{every} customer of any feasible order between them.

Make an event for each customer and listed time in its windows. Add a separate unlabelled source at $(a,0)$ and sink at $(b,B)$. Join events at sites $v,w$ and times $t,t'$ by an arc of length $t'-t$ if $d(v,w)\le t'-t$, where $d$ denotes directed distance. Allow zero-time moves. No arc enters the source or leaves the sink. Lengths telescope to $B$. Travel and waiting realize every source--sink walk.

For event set $X$ let $\pi(X)$ be its customer labels. The reward $f(\pi(X))$ is submodular by diminishing returns, since a repeated label adds nothing. Take a feasible comparison set $Y$ of at most $s$ customers in service order. Its two subsequences have sets $Y_1,Y_2$ satisfying
\[
                   f(Y)\le f(Y_1)+f(Y_2)\le2\max\{f(Y_1),f(Y_2)\}.
\]
Each has at most $s$ witnessing events. Apply Theorem~\ref{walk}(i) to the event graph with this bound. Trying $s=1,\ldots,n$ and keeping the best answer gives the guarantee simultaneously for all $s$. In particular the ratio is $O(\log k)$ if an optimum serves $k\ge1$ customers.
\end{proof}

Chekuri and P\'al~\cite[Section~4.1]{cp} also allow disjoint windows with different profits for a customer, counting only the most profitable visit. Corollary~\ref{windowcor} applies here as well. For each customer take the maximum profit of its events in $X$, or zero if absent. The sum of these maxima is submodular. Fix a best visit and its window for each customer in the comparison before applying Lemma~\ref{grid}. The proof preserves each chosen window.

\newhead{Two matroids}

\begin{cor}\label{matroid}
Maximizing a monotone submodular reward on common independent sets of exactly $K\ge1$ elements of two matroids admits ratio $O(\log K)$. This includes bipartite perfect matchings.
\end{cor}
\begin{proof}
The reduction of Chekuri et al.~\cite[Theorem 3]{crsv} makes polynomially many submodular orienteering calls. For fixed $\epsilon>0$ the loss is $\alpha+1+\epsilon$ if the calls achieve factor $\alpha$ against walks of at most $2K$ edges. Such a walk visits at most $2K+1$ distinct vertices. Thus $s=2K+1$ in Theorem~\ref{walk}(i) suffices regardless of the ground-set size. With~\cite{cp} the same reduction gives the logarithmic ratio in quasipolynomial time~\cite[Corollary~4]{crsv}. Test feasibility first by matroid intersection. For matchings use the partition matroids for the two sides.
\end{proof}

\hd{An open question}
Can one obtain an $O(\log^2 d)$-approximation for Generalized Connectivity? In Corollary~\ref{gc} the extra factor $\log m$ pays for the levels of the binary tree of rounds.

\section*{Use of AI}
The authors used large language models, including OpenAI ChatGPT, to explore proof strategies, develop mathematical arguments, test examples, check proofs and assist with writing and revision. The authors take responsibility for the manuscript.

\appendix
\section{Keeping few histories}\label{histproof}

Keeping one word per last letter can cost $\Theta(N^2)$. Allow all binary words and keep only $0^t$ and $1^t$ at step $t$. An execution alternating letters then pays $t$ at every step $t\ge2$. We bisect time to limit how often long suffixes change.

Hajiaghayi and Yun~\cite[Section~7]{hy} successively halve the suffix length and use prefix entropy to bound the mean exchange cost over the records. We use token ranks to bound the cost along every execution. Lemma~\ref{seedbound} bounds the ranks and counts all states, even those no execution reaches.

A transition appends a legal letter to form a \defn{proposal}, then routes it to a stored word of the same length ending in that letter. Each word has an integer score. Appending leaves it unchanged. Routing sets a pointer to the target state. It never copies the target's word into the call that made the proposal.

\hd{The cost of a change}
Write $D=\log N$. Each transition is settled at one scale $\ell\in\{1,2,4,\ldots,N/2\}$. We arrange that it replaces at most $4\ell$ positions and never decreases score. At a multiple of $\ell$ this suffices. At any other step a transition settled at scale $\ell$ must increase the score by at least $\ell$.

These two conditions explain the construction. Changes at multiples of $\ell$ cost at most $(N/\ell)4\ell=4N$ per scale. All other changes together cost at most four times the final score. Thus a score bound of $O(ND)$ suffices. We will obtain it by giving each position a rank of $O(D)$, with score equal to the sum of ranks.

\hd{How states are shared}
At an interval end we keep a highest-scoring proposal per last letter. In the interior we save some proposals in batches, increasing the scores of those saved. A later proposal with the same time, last letter and old score can then go to the higher-scoring copy. We save a batch when its words share enough of their prefixes. When we decline to save it, we charge the work to the distinct tokens defined below.

\hd{An example with four steps}
Allow every binary word. At time two we may route $00,10$ to $00$ and $01,11$ to $01$. At time three, both $000$ and $010$ may go to $000$. Both transitions reaching $000$ preserve the new letter $0$. At step four we may again keep one word per last letter. For instance, the proposal $010$ and the target $000$ share just the prefix $0$. We pay for the two positions of the new suffix $00$, although the last letter agrees.
\begin{center}
\begin{tikzpicture}[x=2.65cm,y=1.42cm,>=Stealth,every node/.style={font=\small}]
\foreach \x/\t in {0/0,1/1,2/2,3/3,4/4}{\node at (\x,1.03) {step $\t$};}
\foreach \x/\y/\t/\id in {0/0/\varnothing/o,1/.45/0/a,1/-.45/1/b,2/.45/00/c,2/-.45/01/d,3/.45/000/e,3/-.45/001/f,4/.45/0000/g,4/-.45/0001/h}
 {\node[inner sep=2pt] (\id) at (\x,\y) {$\t$};}
\foreach \i/\j in {o/a,a/c,a/d,b/c,c/e,c/f,d/f,e/h,f/h,f/g}
 {\draw[gray,->] (\i)--(\j);}
\foreach \i/\j/\u in {o/b/1,b/d/1,d/e/0,e/g/0}
 {\draw[very thick,->] (\i)--node[font=\scriptsize,fill=white,inner sep=1.1pt] {$\u$} (\j);}
\end{tikzpicture}\par
\piccap{The bold execution chooses $1100$ and finishes at the stored word $0000$.}
\end{center}

More generally, within one recursive call on steps nine through twelve we require agreement through position four. Two words reaching step ten in that call can differ only in their last six positions. In this way the interval length bounds the cost of a change even late in the walk.

\newhead{Constructing the transitions}

Tag each occurrence of a letter with a \defn{token} carrying a position $i$, a letter, a nonnegative integer rank $r$ and a scale $h$ that is a power of two. Tokens with identical data may have different identities. Sharing a token means sharing its identity. Each token will determine the entire tagged prefix through its position. An append creates a fresh token of rank zero and scale one. The legality rule ignores tags.

Bisect $(0,N]$ into halves down to unit intervals. A call on $J=(a,a+\ell]$ receives a nonempty list of states called \defn{seeds}. Their lengths lie in $[a,a+\ell)$, and their words agree, including tags, through position
\[
                           b_J=\max\{0,a-\ell\}.
\]
A seed of length $t$ needs transitions at step $t+1$. The initial call on $(0,N]$ has just the empty word. Each nonunit call maintains a separate queue of child calls for each half. We give the recursion first and specify routing and the saving test below.

\begin{algorithmic}{Processing an interval with given seeds}\label{process}
\item If the interval has length one, append each legal letter to each seed and route the resulting proposal by the table below. Return.
\item For each half $J=(a,a+\ell]$, left before right, initialize a queue, a table of saved states and a boundary list, all empty. Execute Steps~3--5 for this half.
\item Take the input seeds of lengths in $[a,a+\ell)$. For the second half include the output states of the first half. Group by tagged prefix through $b_J$ and enqueue one call on $J$ for each group.
\item While the queue is nonempty, remove its first call $c$ and run it to completion. If its batch of records passes the test in Section~\ref{batch}, save the promoted copies under their original keys. Enqueue one call on $J$ with all these copies as seeds.
\item For each last letter on the boundary list, make a highest-scoring proposal with that letter an output state. Direct all transitions listed for the letter to this state.
\end{algorithmic}

Each table belongs to one half of one parent call. It persists until the queue is exhausted. A record retains the original proposal. Redirection sets a pointer, whereas \defn{promotion} creates a copy with fresh token identities at the affected positions.

\hd{Routing a proposal}
A proposal of length $t$ ending in letter $z$ with score $q$ has key $(t,z,q)$. Inspect the active queues from the root down towards the unit call. At the queue for $J=(a,a+\ell]$ with active call $c$, use the first applicable line.
\begin{center}
\small\renewcommand{\arraystretch}{1.14}
\begin{tabular*}{\linewidth}{@{\extracolsep{\fill}}p{.221\linewidth}p{.345\linewidth}p{.34\linewidth}@{}}
\toprule
Test & Current transition & Record for later use\\
\midrule
$t=a+\ell$ & Defer until Step~5. Stop. & Add to the boundary list.\\
Key in the table & Go to its saved state, gaining at least $\ell$ in score. Stop. & No change.\\
Otherwise & Continue down with the original proposal. & Record the first proposal of this key during $c$.\\
\bottomrule
\end{tabular*}
\end{center}
The unit interval always stops the inspection. A proposal can be recorded at several levels, but just one settles its transition. A saved state may receive a transition before its continuation is built. Fix the queue order and all ties deterministically.

For the four-step example, the queue for $(2,4]$ records the first time-three proposal ending in $0$ with score zero before the unit queue settles the boundary. Even if $010$ is recorded and the transition goes to $000$, the word kept for possible promotion is still $010$.

\hd{Why routing works}
Only the first boundary encountered handles a proposal. Thus an output state either continues in the second half of its parent or ends at time $N$. A saved state starts as a seed, making no proposal at its own length. Every state below layer $N$ passes to exactly one unit call for extension. Unreachable states can be deleted at the end.

Within a call on $I$ all proposals agree through $b_I$, since $b_J\ge b_I$ for its children and promotion in $J$ preserves the prefix through $b_J$. Thus each promoted batch satisfies the seed condition. A transition settled in the queue for $J$ can join \emph{different} calls on $J$. Use the prefix $b_I$ of their common parent $I$. Since $|I|=2\ell$, at most $4\ell$ positions follow $b_I$, so $\Delta\le4\ell$. Boundary choices never decrease score. At a table hit the old scores agree by the key, so we need promotion to gain at least $\ell$.

\newhead{Saving a batch}\label{batch}

For a child call $c$ on $J=(a,a+\ell]$, let $k_c$ count its recorded keys, and let $T_c$ be the set of distinct tokens after position $b_J$ in the recorded proposals. No key recorded by $c$ can enter this queue's table while $c$ is running. Only a completed call in this queue can add a key.

We measure the number of distinct tokens, giving greater weight to higher ranks. The radix $\beta$ is chosen so that a polynomial in the alphabet size $m$ and in $N$ has logarithm $O(D)$ in base $\beta$. A constant radix could leave an unwanted $\log m$ term in the rank bound. Set
\[
 \beta=2^{\max\{1,\lceil(\log m)/D\rceil\}},\qquad
 R=1024\beta^8,\qquad \theta=128(m+N)R^D .
\]
Thus $m\le\beta^D\le mN$. Write $d_c$ for the depth of $c$, with the root at depth zero. Save the batch, calling $c$ \defn{marked}, precisely when
\begin{equation}\label{mark}
 a\ge\ell,\qquad k_c>0,\qquad
 w_c:=\frac1\ell\sum_{\tau\in T_c}\beta^{r(\tau)}
                   \le\theta R^{-d_c}k_c .
\end{equation}
At $a=0$ there is at most one initial group and we add no further calls to that queue. The factor $R^{-d_c}$ lets the count at each depth pay for the next. The numerical constants are used only in Lemma~\ref{seedbound}.

\hd{Promotion}
A token may occur in many proposals of different lengths. To share new tokens between proposals ending at nearby times, use the same bisection of time. For a recorded proposal of length $a<t<a+\ell$ and a position $b_J<i\le t$, let $K_i(t)$ be the largest interval in the bisection containing step $t$ whose size $h$ satisfies
\[
                  h\le\ell,\qquad h\le\min K_i(t)-i+1 .
\]
Here $\min K$ is the first integer in $K$. A singleton works. For $j=t-i+1$,
\begin{equation}\label{dyads}
                             j/4\le h\le j .
\end{equation}
Indeed admissibility gives $h\le j$, and $j\le2\ell$ gives the lower bound when $h=\ell$. If $h<\ell$ the parent of size $2h$ fails the second test, so its last step is less than $i+4h-1$.

Promotion adds eight to the rank, less a penalty for small scales. The penalty averages at most six and makes the weights at small scales summable. Replace the old token $\tau$ of rank $r$ by one of scale $h$ and rank
\begin{equation}\label{promotion}
                  r'=\max\{0,r+8-2\log(\ell/h)\}.
\end{equation}
Within the batch assign one new token to each pair $(\tau,K_i(t))$. Use fresh identities across batches.

\begin{lem}\label{gain}
Each token determines the tagged prefix through its position. Promotion increases the score of each saved word by at least $\ell$.
\end{lem}
\begin{proof}
Induct in order of token creation. The prefix assertion holds on appending a fresh token. When two replacements use the same new token, their old prefixes agree by induction. At an earlier affected position $i'<i$, the interval $K_i(t)$ is admissible for $i'$. Its largest admissible ancestor for $i'$ is the same for all $t$ in that interval, so the new tags also agree at earlier positions.

There are $b=t-b_J$ affected positions, with $\ell\le b\le2\ell$ since $a\ge\ell$. Let $h_j$ denote the chosen scale at age $j=t-i+1$. Each $\log(\ell/h_j)$ is a nonnegative integer. Count one unit for each level it reaches. By~\eqref{dyads}, $h_j\le\ell/2^k$ implies $j\le4\ell/2^k$. Hence
\[
 \sum_{j=1}^b\log(\ell/h_j)
   =\sum_{k\ge1}\bigl|\{j:h_j\le\ell/2^k\}\bigr|
   \le 2b+\sum_{k\ge3}4\ell/2^k
   =2b+\ell\le3b .
\]
Truncation at zero only helps. By~\eqref{promotion} the score increases by at least $8b-6b=2b\ge\ell$.
\end{proof}

\hd{Termination}
Each call creates at most one further call in its queue, with strictly larger minimum seed length, since every recorded proposal requires an append. Induction on interval length gives termination. Each promotion acts on an original proposal. Even if several queues record it, each operates on the original tags. Along the ancestry of a word, an append separates successive promotions. Hence a rank at length $t$ is at most $8t$, a score is at most $8N^2$ and the number of possible keys is at most
\[
                             K_0=mN(8N^2+1).
\]

\newhead{Counting tokens and calls}

We first count how often an old token is charged, then how much weight it can create in a promotion. We count a token in a call if it occurs in a seed or a word constructed in that call or its descendants. A pointer to a word elsewhere contributes no tokens.

\begin{lem}\label{unique}
For a token $\tau$ at position $i$ and an interval $J$ with $b_J<i$, at most one call $c$ on $J$ has $\tau\in T_c$.
\end{lem}
\begin{proof}
For each ancestor interval $J'$ of $J$, including $J$ itself, we prove that at most one call on $J'$ contains $\tau$ in a seed or in a word constructed anywhere in its recursive work. This holds at the root. By induction only one call on the parent of $J'$ can contain $\tau$. Consider its queue for $J'$, where $b_{J'}\le b_J<i$.

There are three possible origins in this queue.
\begin{itemize}[itemsep=1pt]
\item If $\tau$ enters among the initial seeds, all seeds containing it agree through $i$ by Lemma~\ref{gain} and hence enter one prefix group. This includes states from the preceding half.
\item If promotion in this queue creates $\tau$, its entire batch goes to one call.
\item If a call creates $\tau$ in its recursive work, that call is its unique origin here.
\end{itemize}
No other call in the queue can acquire $\tau$. Every later promotion here assigns a fresh identity to position $i$ whenever that position is present, since $i>b_{J'}$. Redirection transfers no tokens, and boundary outputs leave only after the queue finishes.
\end{proof}

Give a token of rank $r$ and scale $h$ weight $\beta^r/h$. Write ${\mathcal W}$ for the sum over all tokens ever created, counting each identity once.
\begin{lem}\label{weights}
We have $\sum_{c\ne\mathrm{root}}w_c\le4{\mathcal W}$. Promotion from $c$ creates tokens of total weight at most $8\beta^8 w_c$ plus the number of new tokens.
\end{lem}
\begin{proof}
\emph{Charges to old tokens.} A token at $i$ in a word of length $t$ satisfies $h\le t-i+1$. This holds at creation and is preserved when the token is retained in a longer word. Pointers never create shorter copies. A call on $(a,a+\ell]$ counting it satisfies $t-i+1\le2\ell-1$, since the proposal is interior. As $h,\ell$ are powers of two, $h\le\ell$. At each $\ell$ there are at most two such intervals, since $a-\ell<i\le a+\ell$ and $a$ is a multiple of $\ell$. By Lemma~\ref{unique} the token contributes at most
\[
                \sum_{\ell\text{ dyadic},\ \ell\ge h}
                           2\beta^r/\ell\le 4\beta^r/h .
\]

\emph{Weight of new tokens.} Fix an old token at $i$ in $T_c$. At a new scale $h<\ell$ the possible intervals $K_i(t)$ are disjoint and lie in $[i,i+4h-1]$ by the failed parent test, so there are at most four. At $h=\ell$ only $J$ is possible. By~\eqref{promotion} and $\beta\ge2$, the new weight is at most
\[
                          1+\frac{\beta^{r+8}}h(h/\ell)^2 .
\]
The additive term covers truncation of a negative rank. Summing the second term over the intervals and using $\sum_{h\le\ell,\ h\text{ dyadic}}h\le2\ell$ gives at most $8\beta^8\beta^r/\ell$. Sum over $T_c$.
\end{proof}

\begin{lem}\label{seedbound}
The number of seed occurrences and the number of states are each $O(m^9N^{21})$. Every rank is at most $40D$.
\end{lem}
\begin{proof}
The root has no entry test, so put $k_{\rm root}=K_0$. Write $s_c$ for the number of seeds of $c$ and put $A=\sum_c R^{-d_c}(s_c+k_c)$. This sum is finite by termination. Fix one parent call $c$ and consider its two child queues together. All the following counts are local to this call.
\begin{enumerate}
\item The marked children together record at most $k_c$ keys. Every key they save reached the last line of the routing table at the parent if it is nonroot, since inspection proceeds from the root down. Each key is saved only once and the time coordinate distinguishes the two queues.
\item The sum of child seed counts is at most $s_c+2k_c$. Parent seeds are distributed once. The intermediate boundary keeps at most one state per last letter, each with a key counted by the parent. Promotions add at most $k_c$ more seeds.
\item At most one child has $a=0$, with $k\le k_c$. Every other unmarked child $c'$ satisfies $R^{-d_{c'}} k_{c'}\le w_{c'}/\theta$ by~\eqref{mark}, since $a$ is a multiple of $\ell$.
\end{enumerate}
Put $U=\mathcal W/\theta$. We claim that
\begin{equation}\label{sumA}
            A\le1+K_0+4A/R+4U,\qquad U\le A/64.
\end{equation}
For the first inequality, count the child seeds, the keys of marked children and the keys of the possible child with $a=0$. Their total is at most $(s_c+2k_c)+k_c+k_c$, with weight $R^{-d_c}/R$ per occurrence. The other children's keys contribute at most $\sum_{c'\ne\mathrm{root}}w_{c'}/\theta\le4U$ over all parents by Lemma~\ref{weights}. Add the root.

For the second inequality, item~1 gives
\[
   M:=\sum_{c\ \mathrm{marked}}R^{-d_c}k_c
           \le R^{-1}\sum_c R^{-d_c}k_c\le A/R .
\]
There are at most $R^D A$ seed occurrences, counting multiplicity. Each unit seed creates at most $m$ fresh appends, and each promoted seed uses at most $N$ new tokens. This pays all unit terms in the weight count. For the remaining promotion weight, apply Lemma~\ref{weights} and~\eqref{mark}. Dividing by $\theta$ gives
\[
    U\le\frac{(m+N)R^D A}{\theta}+8\beta^8 M
       \le\frac A{128}+\frac A{128}=\frac A{64}.
\]
Since $4/R+1/16<1/2$,~\eqref{sumA} gives $A\le2(1+K_0)$.

Now $R^D=N^{10}\beta^{8D}\le m^8 N^{18}$, so $R^D A=O(m^9N^{21})$. Each state is a seed somewhere, except for at most $m$ final boundary outputs. For any rank $r$,
\[
               \beta^r\le N{\mathcal W}\le4N(1+K_0)(m+N)R^D
                   \le80m^2N^5 R^D\le\beta^{40D},
\]
using $m,N\le\beta^D$ and $\beta\ge2$.
\end{proof}

\begin{proof}[Proof of Lemma~\ref{history}]
Each call has at least one seed. Each unit seed generates at most $m$ proposals, each inspected in at most $D$ queues. All weights have polynomial bit length even under the preliminary bound $r\le8N$. Lemma~\ref{seedbound} therefore gives polynomial time.

The score of a word is at most $40DN$ by Lemma~\ref{seedbound}. By Lemma~\ref{gain} each redirection to a saved state increases score by at least its scale. The argument at the start of the appendix now bounds the execution cost, including appends, by
\[
                       4(40DN)+4DN+N\le165DN\le256DN .
\]
Thus we may take $\Lambda=256D$. Removing tags can only shorten a replaced suffix. For ordinary orienteering, $m\le n(2N+1)$ and $N=O(s)$ give $O(n^9s^{30})$ states per guess.
\end{proof}
\needspace{9\baselineskip}
\section{Rounding service times}\label{windproof}

Zhao and Xiao~\cite[Lemma~16 and Appendix~A]{zdir} give a time grid and shortcuts that preserve at least half the customers by number. A single omitted customer may carry all the reward. We make both shortcut choices, one in each of two schedules.

\begin{lem}\label{grid}
One can construct in polynomial time a single list of times for all feasible orders of distinct customers. Each such order is covered by two possibly overlapping subsequences, each feasible at listed times with the same start and end constraints. For any choice of a witnessing window at each visit, the subsequences can preserve these windows.
\end{lem}
\begin{proof}
Scale all data to integers by a common denominator, clip windows to $[0,B]$ and drop empty windows. Include the start and end as visits pinned at times $0,B$. Put $M=n+2$. Form all estimates $\widehat\tau=\lambda\pm d(x,y)$ for window endpoints or pins $\lambda$ and sites $x,y$ at finite directed distance, allowing $x=y$. Our list is
\[
 \mathcal G=[0,B]\cap
 \{\widehat\tau+z\,2^e/M: z,e\in\mathbb Z,\ |z|\le6M,\ 0\le e\le\lceil\log(B+1)\rceil\}.
\]
The scaled $B$ has polynomial bit length. The algorithm outputs only this list, which uses all input window endpoints and may contain rational times. The two schedules are witnesses in the analysis.

Fix a feasible order, a witnessing window for each visit, and integral service times $\tau_i$ at sites $v_i$, obtained for example by earliest service. Let $\gamma_i$ be the distance from $\tau_i$ to the nearer window endpoint and $\widehat\tau_i$ a closest estimate. Put $\xi_i=|\tau_i-\widehat\tau_i|/2$, so $2\xi_i\le\gamma_i$.

\hd{Two possible shortcuts}
For $\xi_i>0$ let $l,r$ be the nearest indices to the left and right of $i$ with $\gamma_l,\gamma_r<\xi_i$. Both exist by the pins. Adding $d(v_l,v_i)$ to the nearer endpoint at $l$ gives an estimate, so
\[
                    2\xi_i\le\gamma_l+\tau_i-\tau_l-d(v_l,v_i).
\]
Thus going directly from $l$ to $i$ leaves at least $\xi_i$ spare time. Subtracting $d(v_i,v_r)$ from the nearer endpoint at $r$ proves the same for the hop from $i$ to $r$.

\hd{Choosing the subsequences}
Each $[l,r]$ is a gap between consecutive indices of margin less than $\xi_i$. Increasing the threshold can only subdivide gaps. Hence the intervals are nested or have disjoint interiors. For each distinct inclusion-minimal interval choose a pivot $i$ of largest threshold giving that interval. In the first subsequence delete all visits strictly between $l$ and $i$, in the second all visits strictly between $i$ and $r$. The chosen intervals have disjoint interiors, so their endpoints and pivots survive in both subsequences and no visit is deleted twice.
\begin{center}
\begin{tikzpicture}[x=1.12cm,y=.66cm,>=Stealth,font=\small]
\foreach \j in {0,1}{
 \foreach \x in {0,3,6}{\fill (\x,\j) circle(1.8pt);}
}
\foreach \x/\v in {0/l,3/i,6/r}{\node[above] at (\x,1){$\v$};}
\foreach \x/\y in {1/0,2/0,4/1,5/1}{\fill (\x,\y) circle(1.45pt);}
\draw[->,very thick] (.08,1)--(2.93,1);
\draw[->,very thick] (3.08,0)--(5.93,0);
\draw (3,1)--(6,1) (0,0)--(3,0);
\node[left] at (-.3,1){first};
\node[left] at (-.3,0){second};
\end{tikzpicture}
\piccap{Each bold shortcut creates spare time. The other subsequence keeps the visits it skips.}
\end{center}

Every original interval contains a chosen interval whose pivot threshold is at least its own. A proper subinterval requires a larger threshold, and for equal intervals we took a largest threshold. In either subsequence every retained visit $i$ with $\xi_i>0$ therefore has a consecutive hop inside its original interval with at least $\xi_i$ spare time. If the hop precedes $i$, advance all visits from its head through $i$ by $\xi_i$. Otherwise delay those from $i$ through its tail by $\xi_i$. All moved visits lie strictly inside the original interval, so their margins suffice.

\hd{Rounding all visits at once}
The preceding shifts are separate arguments for individual visits. Let $E,F$ be the earliest and latest feasible schedules for the retained order with its fixed windows. A forward scan taking the earliest possible arrival in each window gives $E$, and a backward scan gives $F$. Both are integral. We have $E_i\le\tau_i\le F_i$ and the shifts show that $\omega_i=F_i-E_i\ge\xi_i$.

For the $j$th survivor $i$, counting pins from one, put $T_i=E_i+\lambda_i\omega_i$ with $\lambda_i\in[(j-1)/M,j/M]$. These choices are feasible simultaneously. At consecutive survivors $i,i'$ the coefficients satisfy $\lambda_i\le\lambda_{i'}$, so
\[
 T_i+d(v_i,v_{i'})
 \le (1-\lambda_i)E_{i'}+\lambda_i F_{i'}
 \le (1-\lambda_{i'})E_{i'}+\lambda_{i'} F_{i'}=T_{i'} .
\]
The first inequality interpolates the two feasible schedules using the earlier coefficient. Each time stays in its chosen window.

If $\omega_i=0$ then $\xi_i=0$, so $\tau_i=\widehat\tau_i$ is on the list. Otherwise $\omega_i$ is a positive integer. Choose $e$ with $\omega_i/2<2^e\le\omega_i$. The allowed interval has length at least $2^e/M$ and lies within $\omega_i+2\xi_i\le3\omega_i$ of $\widehat\tau_i$. It therefore contains a listed time with $|z|\le6M$.
\end{proof}

\newhead{Capped rewards with one window}\label{capwin}

Let $n$ customers each have one closed window. Suppose the reward on the distinct customers served is a sum of $s$ capped supply rows as in Theorem~\ref{walk}(ii). Put $\phi(n)=\sqrt{\log n/\log\log n}$, with both logarithms bounded below by one. The additive algorithm of Zhao and Xiao~\cite[Theorem~2]{zdir} gives the following refinement of Corollary~\ref{windowcor}.

\begin{cor}\label{winrow}
Directed orienteering with one time window per customer and $s$ capped rows admits ratio
\[
                  O\bigl(\min\{\log n,\,\log s+\phi(n)\}\bigr)
\]
with the original time budget.
\end{cor}
\begin{proof}
Corollary~\ref{windowcor} gives the first bound. For the second, applying the capped rule to event copies could count the same customer's supply many times. We use listed times only at the ends of steps and keep payments on the original customers.

Check endpoint feasibility first. A singleton is feasible if the walk can serve that customer within its window and reach the sink on time. As in Section~\ref{credit}, double the best feasible singleton value to guess $\widehat W\in[W^*/2,W^*]$, where $W^*$ is the optimum. Handle zero reward directly. By Lemma~\ref{grid} and subadditivity one grid schedule has reward at least $W^*/2$. Dropping rows with $b_i<\widehat W/(4s)$ leaves at least $\widehat W/4$. Use Lemma~\ref{history} with $N$ the least power of two at least $s+2$, and take $u$ from~\eqref{unit} with the additive approximation factor $\rho=O(\phi(n))$.

A letter is a customer event $(y,t')$ at a listed time in its window from which the sink is reachable by $B$. Start at $(a,0)$. From $(x,t)$ to $(y,t')$ with $t'\ge t$, use fresh terminals at $x,y$ with budget $t'-t$. Clip the original windows to $[t,t']$, drop empty ones and translate by $-t$. Skip the call if $d(x,y)>t'-t$. Otherwise run deterministic additive orienteering with the unpaid supply in open rows as prizes. Wait at $y$ until $t'$ if necessary. Internal services may occur off the grid. Accept a step earning at least $u$ and pay exactly $u$ by the rule of Section~\ref{credit}. Repeated services can be dropped while keeping the visits, since total payments from each customer never exceed its supplies.

Trace the fixed grid schedule. Take the shortest remaining prefix of unpaid prize at least $\rho u$, keeping its last event as the next start. The prefix certifies a legal step and the skipped part has prize less than $\rho u$. If no such prefix exists, skip the remainder and stop. Redirection preserves location and time. The residual on customer labels satisfies~\eqref{drop}, so an early stop would give, just as in Section~\ref{account},
\[
                  \widehat W/4\le N\rho u+\Lambda Nu=\widehat W/8 .
\]
Thus a full word exists. Finish it directly. Its reward is at least $Nu/2\ge W^*/[32(\Lambda+\rho)]$. Return the best result over the guesses. In each feasible additive call include the best feasible singleton for the clipped windows and prescribed endpoints as a fallback, if one exists. This bounds the factor by $n$. We may thus try powers of two through $2^{\lceil\log n\rceil}$ for $\rho$, keeping the guess and all tie breaking fixed throughout a run, including replay.
\end{proof}

With one nonbinding cap the reward is additive. Thus the lower bound of Zhao and Xiao~\cite[Theorem~3]{zdir} excludes $o(\phi(n))$ under $\mathrm{NP}\not\subseteq\mathrm{SUBEXP}$.

\needspace{12\baselineskip}
\section{Further covering applications}\label{other}

\newhead{Several roots and several charge scenarios}

In \defn{multiroot weighted covering} there are $g$ common supply rows. Each root specifies its own quotas, which its component must meet. In \defn{Generalized Point-to-Point Connection} each vertex has $d$ signed charges. Every component, including an isolated vertex, must have nonnegative total charge in each coordinate. Both objectives minimize edge cost.

\begin{cor}\label{multi}
Multiroot weighted covering and Generalized Point-to-Point Connection with $d$ charge scenarios admit deterministic approximations of ratios $O(\log^2 g)$ and $O(\log^2 d)$, respectively.
\end{cor}
\begin{proof}
Use the reductions of Nutov and Vaknin~\cite[Sections~4.2--4.3]{nv} and the local-to-global theorem of Zhao and Xiao~\cite[Theorem~1]{zx}. For one charge scenario the latter already gives ratio $8+\epsilon$. In both problems feasibility of a vertex set as a component is polynomial-time testable. The empty set is feasible, and the union of disjoint feasible sets is feasible. Hence the deficient sets form a disjointness-compliable family by~\cite[Lemma~1]{zx}. Test each connected component for feasibility, solve separately and contract zero-cost edges.

\hd{The local problem}
In a call of~\cite[Section~2.2]{zx} the vertices are partitioned into classes. The classes in a region have feasible union. Exactly one class $A$ in the region is deficient. We seek a cheapest tree on a selection of classes \emph{in the region} including $A$ whose union is feasible. Compute distances through all classes with free travel inside classes. Passing through an unselected class earns no supply.

For multiroot covering take in each row the maximum quota of roots in $A$, or zero for an empty maximum. Give each selected class, including $A$, its total supply once. All other selected classes already meet their own roots' quotas and supplies are nonnegative. Thus the new quotas are necessary and sufficient.

For charges let $b_i(U)$ denote the total charge of class $U$ in coordinate $i$. Whenever $b_i(A)<0$, set the quota to $-b_i(A)$, give $A$ zero supply and every other selectable class $U$ supply $b_i(U)\ge0$. The other coordinates stay nonnegative. Both transformations preserve the cost of every selected tree and give weighted covering rooted at $A$.

\hd{A deterministic cost test}
The randomized step in~\cite[Section~4.3]{zx} repeats the local covering algorithm of Gupta and Srinivasan~\cite{gs}. For $q=g$ or $d$, Corollary~\ref{cover} guarantees a factor $\alpha=O(\log^2 q)$ on every call.\footnote{For the cost test on line~16 of Algorithm~1 in~\cite{zx} take $D=\lceil\log(q+2)\rceil$, $K=64(256D+12)$ and $\alpha=64(1+\lfloor\log q\rfloor)(1+K)$. By Appendix~\ref{histproof} and Section~\ref{account}, $\Lambda\le256D$ and $\rho=12$, so \collect\ costs at most $2KB$. For completion alone Algorithm~\ref{quotaalg} with $\eta=1/8$ spends at most $32B$ on $H$ and accepts fewer than $16$ purchases. Only the returned candidate is bought. There are at most $1+\lfloor\log q\rfloor$ halvings and a budget within a factor two above optimum. Test zero cost separately.}
With fixed tie breaking, the cuts, Gomory--Hu tree, Steiner forest routine, ellipsoid method and budget search in~\cite[Algorithm~1 and Section~3.6]{zx} are deterministic. Taking $\theta=\zeta=1/2$ in equation~(13) of~\cite{zx} gives ratio $\tfrac94(4+2\alpha)=O(\log^2 q)$.
\end{proof}

Conversely, give vertex $v$ charge $a_{iv}$ in scenario $i$ and subtract $q_i$ at $r$. Only the root component can be deficient. Thus weighted covering reduces to the charge problem with the same optimum and number of rows, transferring the exponent lower bound for Group Steiner Tree.

\newhead{Latency with supply quotas}\label{latsec}

In a symmetric metric on $n$ sites a walk starts at $r$. Each of $g$ requests has weight $w_i$, quota $q_i$ and supply $a_{iv}$ at site $v$, all nonnegative. A site contributes once. The \defn{completion time} $C_i$ is the first time the sites visited supply at least $q_i$. Assume all requests are feasible. For cardinality quotas Im, Nagarajan and van der Zwaan~\cite[Theorem~1.2]{im} gave ratio $O(\log^2 n)$.

\begin{cor}\label{lat}
Minimizing $\sum_i w_iC_i$ admits ratio $O(\log\min\{n,g\})$.
\end{cor}
\begin{proof}
Complete zero quotas at time zero and visit all sites at distance zero from $r$. Defer any remaining requests of zero weight to the end. If positive weight remains, let $b$ be the smallest positive distance. In phase $j=0,1,\ldots$ use budget $B_j=2^j b$. Keep the original supplies and quotas of the unfinished requests. Divide each row by its quota and normalize the remaining weights to sum to one. Apply Proposition~\ref{propquota} with $\eta=1/16$. Double the returned tree and append the resulting tour at $r$.

Let $R_j$ be the unfinished weight before phase $j$ in the original units and $F(t)$ the unfinished weight at time $t$ on an optimum walk. Its prefix up to time $B_j$ spans a tree of cost at most $B_j$ completing weight at least $R_j-F(B_j)$ among the current requests. Earlier visits can only help. Thus
\[
                      R_{j+1}\le F(B_j)+R_j/4 .
\]
An optimum can visit all sites within $n$ times the largest distance by shortcutting. From then on each phase leaves at most a quarter of its starting weight. The encoding lengths of the distances and of the ratio of total to minimum positive weight bound the number of phases polynomially.

Put $S=\sum_{j\ge0} B_jR_j$, with $R_j=0$ after termination. During phase $j$ at most weight $R_j$ is waiting, for a duration of $O(B_j\log\min\{n,g\})$. The latency is therefore $O(\log\min\{n,g\})S$. Shifting indices gives
\[
 S\le bR_0+2\sum_{j\ge0}B_jF(B_j)+S/2\le5\opt+S/2 .
\]
Indeed $bR_0\le\opt$ and $B_jF(B_j)\le2\int_{B_j/2}^{B_j}F(t)\,dt$. These intervals have disjoint interiors and $\int_0^\infty F(t)\,dt=\opt$. Thus $S\le10\opt$.
\end{proof}

\hd{Sharpness}
Even with unit weights and ordinary groups, ratio $\alpha(g)=O(\log^{1-\epsilon}g)$ would contradict the hardness in Section~1. A Group Steiner tree of cost $C$ gives latency at most $2Cj$ for any $j$ remaining groups by doubling. An approximate walk therefore reaches half of them by time $4\alpha(j)C$. Buy this prefix and repeat. The union spans a solution of cost $O(C\log^{2-\epsilon}g)$.

\hd{General submodular requests}
In Minimum Latency Submodular Cover~\cite{im} each request has a monotone submodular function with values in $[0,1]$ and full value one. It finishes when its value reaches one. For unit weights and a known lower bound $\epsilon$ on positive marginal gains, Theorem~\ref{walk}(i) with $s=n$ and enumeration of the endpoint gives a reward factor $O(\log n)$ with length factor one. Substitution in~\cite[Theorem~3.3]{im} gives ratio $O(\log n\log(2/\epsilon))$.

\newhead{Hidden demands}

In \defn{Isolation} a hidden set is drawn from $m$ distinct scenarios with known probabilities. Visiting a vertex reveals whether it belongs to the set. We minimize the expected travel needed to identify the set and return to the root. \defn{Adaptive TSP} also requires visiting all members of the realized set.

\begin{cor}\label{adaptive}
Isolation and Adaptive TSP admit ratio $O(\log^2 m)$.
\end{cor}
\begin{proof}
Gupta, Nagarajan and Ravi~\cite[Theorem~4 and Lemma~17]{gnr} give ratio $O(\beta\log m)$ using rooted tours of length at most $\beta B$ that collect at least a quarter of the maximum group profit attainable in length $B$.

Among the remaining scenarios, take the majority answer at each point by \emph{number} of scenarios, breaking ties consistently. The group for scenario $i$ consists of points where its answer differs from the majority. Its weight in the latency instance is the \emph{conditional probability} of $i$ among the remaining scenarios. The reduction uses both these weights and unit profits.

For either choice the profit of the groups met is submodular and at most $m$ vertices witness it. A comparison tour spans a rooted tree of cost at most $B$. By Theorem~\ref{master}(i), doubling the returned tree gives at least half the optimum profit with $\beta=O(\log m)$.
\end{proof}
\end{document}